\documentclass[pdflatex,sn-nature]{sn-jnl}

\usepackage{graphicx}%
\usepackage{multirow}%
\usepackage{amsmath,amssymb,amsfonts}%
\usepackage{amsthm}%
\usepackage{mathrsfs}%
\usepackage[title]{appendix}%
\usepackage{xcolor}%
\usepackage{textcomp}%
\usepackage{manyfoot}%
\usepackage{booktabs}%
\usepackage{algorithm}%
\usepackage{algorithmicx}%
\usepackage{algpseudocode}%
\usepackage{listings}%
\usepackage{siunitx}

\theoremstyle{thmstyleone}%
\theoremstyle{thmstyletwo}%

\theoremstyle{thmstylethree}%

\begin{document}

\title{Traceable Calibration and Phase-Space Characterization of IQ-Modulated Coherent States}


\author*[1]{\fnm{Yijian} \sur{Meng}}\email{yme@dfm.dk}

\author[1]{\fnm{Luiz} \sur{Couto Correa Pinto Filho}}\email{lco@dfm.dk}

\author[2]{\fnm{Jesper Bjerge} \sur{Christensen}}\email{jbc@dfm.dk}

\author[3]{\fnm{Luke} \sur{Arabskyj}}\email{luke.arabskyj@npl.co.uk}

\author[4]{\fnm{John H.} \sur{Lehman}}\email{john.lehman@nist.gov}

\author[5]{\fnm{Adnan A. E.} \sur{Hajomer}}\email{aaeha@dtu.dk}

\author[3]{\fnm{Christopher J.} \sur{Chunnilall}}\email{christopher.chunnilall@npl.co.uk}

\author*[1]{\fnm{Mikael} \sur{Lassen}}\email{ml@dfm.dk}

\affil[1]{\orgdiv{Department of Quantum Metrology}, \orgname{Danish Fundamental Metrology A/S}, \orgaddress{\street{Kogle Alle 5}, \city{Hørsholm}, \postcode{2970}, \country{Denmark}}} 

\affil[2]{\orgdiv{Department of Photonics}, \orgname{Danish Fundamental Metrology A/S}, \orgaddress{\street{Kogle Alle 5}, \city{Hørsholm}, \postcode{2970}, \country{Denmark}}} 

\affil[3]{\orgname{National Physical Laboratory}, \orgaddress{\street{Hampton Road}, \city{ Teddington}, \postcode{TW11 0LW}, \country{U.K}}}

\affil[4]{\orgdiv{Sources and Detectors Group}, \orgname{National Institute of Standards and Technology}, \orgaddress{\street{325 Broadway}, \city{Boulder}, \postcode{80305}, \state{CO}, \country{USA}}}

\affil[5]{\orgdiv{Center for Macroscopic Quantum States (bigQ), Department of Physics}, \orgname{Technical University of Denmark}, \orgaddress{\postcode{2800} \city{Kongens Lyngby}, \country{Denmark}}}


\abstract{We present an SI-traceable metrological framework for quantitative characterization of IQ-modulated coherent states using independently calibrated balanced heterodyne detection and optical radiometry. Four-state quadrature phase-shift keying (QPSK) coherent states are characterized over detected mean photon numbers from $0.41$ to $4.62$ photons. Shot-noise-referenced phase-space reconstruction enables determination of quadrature displacements, optical phases, covariance matrices, and excess noise.  Independent radiometric cross-validation reveals linear photon-number scaling with a mean discrepancy of $+1.6 \pm 2.8\,\%$ ($+0.07 \pm 0.11\,\unit{\deci\bel}$, $k = 2$) across a $3.33\,\%$ ($k = 2$) median expanded photon-number uncertainty. The reconstructed states exhibit near-unity purity, excess noise consistent with the shot-noise limit, and optical phase jitter of $\sigma_Q = 1.07^{+0.11}_{-0.09}\,^\circ$, while electrical IQ drive fluctuations contribute less than $1\,\%$ of the observed phase variance. This experimentally validated framework establishes a reproducible and uncertainty-quantified methodology for coherent-state transmitter and receiver characterization, supporting security-relevant parameter estimation in continuous-variable quantum key distribution (CV-QKD), independent device validation, and international quantum technology standardization.}

\keywords{SI-traceable quantum metrology, IQ modulation, coherent-state calibration, phase-space characterization, quantum key distribution, quantum sensing}

\maketitle

\section{Introduction}
\label{sec1}

The reliable development and deployment of quantum technologies increasingly require measurement procedures that establish quantitative links between experimentally accessible observables and the underlying quantum-state parameters. Metrological traceability to the International System of Units (SI), supported by validated calibration procedures and comprehensive uncertainty evaluation, provides a foundation for reproducible device characterisation, independent performance verification, and interlaboratory comparability \cite{bibVIM,bibChunnilallMetrology2014,bibNPLQuantumNetwork2024,bibCENRoadmap2025}. These capabilities are becoming essential across quantum computing, sensing, and communication, where technological performance depends on the accurate preparation, manipulation, and measurement of quantum states \cite{bibKanekoMetrology2026,bibLabontePhotonics2024}. In particular, harmonised metrological procedures are important for establishing reliable performance benchmarks, evaluating implementation imperfections, and supporting emerging standardisation and certification frameworks \cite{ETSIQKD0032018,bibRastelloMIQC2014,bibCENJTC22,bibETSIQKD011}.

Optical coherent states constitute fundamental resources for continuous-variable quantum communication and a broad range of coherent optical technologies. In-phase/quadrature (IQ) electro-optic modulation enables programmable control of optical field amplitude and phase and is widely employed in Gaussian- and discrete-modulation continuous-variable quantum key distribution (CV-QKD) \cite{bibIQCVQKD,bibModLeakage2022,bibDMComposable2025}. Related modulation techniques underpin coherent optical communications, microwave photonics, and optical signal processing \cite{bibCoherentOpticalComm,bibMicrowavePhotonics,bibIQVectorTransmission}, as well as coherent LiDAR, interferometric sensing, and distributed fibre-optic measurements \cite{bibNatureIQ2026,bibLidarEngine2024,bibDistributedCoherentSensing2025}. Across these applications, accurate knowledge of the prepared optical amplitude, phase, and quadrature noise is necessary for quantitative performance assessment and reliable operation. However, the electrical control parameters applied to an IQ modulator do not uniquely determine the optical states realised experimentally. Nonlinear electro-optic response, bias drift, imperfect quadrature orthogonality, phase fluctuations, and optical losses can introduce deviations between nominal modulation settings and the prepared coherent-state parameters. Furthermore, detector inefficiency, electronic noise, finite measurement bandwidth, and uncertainty in shot-noise normalisation can affect the inferred optical displacement and quadrature covariance. These effects are particularly relevant to CV-QKD, where accurate characterisation of modulation variance, state-preparation noise, and receiver performance is required for security-relevant parameter estimation and the evaluation of practical implementation imperfections \cite{bibPracticalImperfections,bibLaudenbachCVQKD,bibLeverrierComposable,bibKanitscharFiniteSize2023,bibDeviceCharacterizationSecurity2026,bibPracticalQKDProofs2026}. Consequently, experimentally reconstructed quantum-state parameters must be accompanied by well-defined calibration procedures, uncertainty budgets, and independent consistency checks.

Previous experimental CV-QKD demonstrations have established high-performance coherent-state preparation using IQ modulation, balanced detection, and experimental modulation-strength calibration \cite{bibIQCVQKD,bibModLeakage2022,bibDMComposable2025}. In parallel, developments in quantum optical metrology have enabled SI-traceable characterisation of photodetectors and coherent optical receivers, including independent determination of effective heterodyne detection efficiency \cite{bibHeterodyneSI,bibTraceableCVQKD2025,bibTraceableCVQKD2026}. Nevertheless, an important metrological challenge is to connect the electrical modulation settings, independently calibrated optical power, and experimentally reconstructed coherent-state observables within a unified and uncertainty-quantified measurement framework. Such an approach must distinguish optical detection losses from electronic noise, establish a reproducible shot-noise reference, and provide quantitative cross-validation of the reconstructed optical amplitude and photon-number scale. Beyond conventional component calibration, these capabilities are relevant to the development of harmonised measurement procedures within CEN--CENELEC JTC~22 and IEC/ISO JTC~3, complementing existing ETSI specifications and ISO/IEC standards for QKD component characterisation and security evaluation \cite{bibCENJTC22,bibIECISOJTC3,bibETSIQKD011,bibISOIEC23837}.

In this work, we establish and experimentally evaluate an SI-traceable metrological framework for the characterisation of IQ-modulated coherent states by combining calibrated optical radiometry with balanced heterodyne detection. The radiometric measurement chain is supported by a NIST-developed InGaAs trap detector employed as a working and transfer standard, for which a bilateral DFM--NPL responsivity comparison provides agreement at the $0.35\,\%$ level \cite{bibRogersTrap2025}. Independently characterised optical transfer factors, photodiode quantum efficiency, frequency-dependent heterodyne detection efficiency, and electronic-noise-subtracted shot-noise measurements are used to establish a quantitative relationship between optical power and the reconstructed coherent-state displacement. Using four-state quadrature phase-shift keying (QPSK), we investigate the optical phase, detected mean photon number, quadrature covariance, excess noise, and modulation linearity over a controlled amplitude sweep. The heterodyne-reconstructed photon-number scale is cross-validated against the calibrated radiometric prediction, while complementary Gaussian and maximum-likelihood reconstructions assess the consistency of the measured phase-space statistics. Simultaneous monitoring of the electrical IQ drive and optical heterodyne signal further enables the separation of measured electrical phase fluctuations from optical phase-estimation noise. Together, these measurements provide a reproducible, uncertainty-quantified methodology for coherent-state transmitter and receiver characterisation, with direct relevance to component validation, interlaboratory comparison, and security-relevant parameter estimation in CV-QKD.


\section{Measurement principle and metrological framework}
\label{sec:framework}

\begin{figure}[h]
    \centering
    \includegraphics[width=0.95\textwidth]{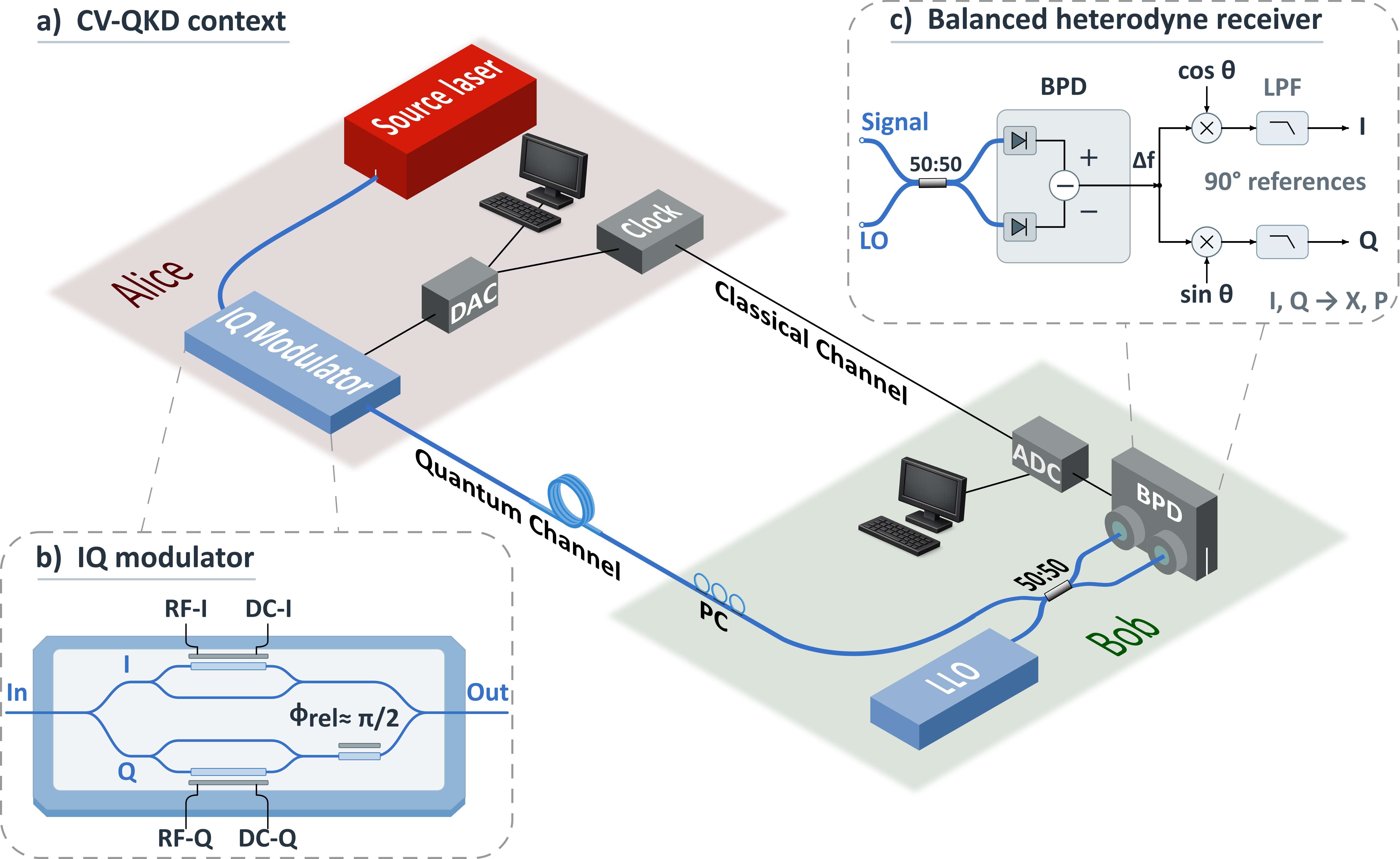}
    \caption{Schematic representation of the continuous-variable quantum key distribution (CV-QKD) architecture and its principal metrological components. (a) Coherent-state preparation at Alice using an IQ modulator driven by controlled RF signals and DC bias voltages, followed by transmission through an optical fibre channel to Bob. (b) Dual-parallel Mach--Zehnder IQ modulator enabling independent control of the optical field quadratures through a nominal $\pi/2$ phase offset. (c) Balanced heterodyne receiver, where interference between the signal and a frequency-offset local oscillator at a 50:50 beamsplitter, followed by balanced photodetection and orthogonal quadrature demodulation, enables phase-space reconstruction. Together, the transmitter and receiver form the basis for the SI-traceable calibration and uncertainty analysis investigated in this work.}
    \label{fig1}
\end{figure}

The proposed metrological framework combines SI-traceable optical radiometry with calibrated balanced heterodyne detection to quantitatively characterize IQ-modulated coherent states. As illustrated in Fig.~\ref{fig1}, the transmitter (Alice) prepares coherent states with controlled amplitude and phase, while the receiver (Bob) reconstructs the corresponding optical field quadratures through interference with a frequency-offset local oscillator. Two complementary measurement approaches are employed. Calibrated optical-power measurements, together with independently characterized optical losses and splitting ratios, provide a radiometric reference for the mean photon number. Balanced heterodyne detection, supported by calibrated receiver efficiency, shot-noise normalization, and electronic-noise characterization, enables reconstruction of the coherent-state displacement, phase, mean photon number, and quadrature covariance. Comparison of the radiometric and heterodyne photon-number estimates within a common uncertainty framework provides quantitative cross-validation of the optical-state characterization. The following subsections establish the quadrature conventions, measurement observables, and SI-traceability relationships underlying the experimental analysis.

\subsection{Quadrature conventions and heterodyne observables}
\label{subsec:heterodyne}

We define the optical field quadrature operators as $\hat{X} = \hat{a} + \hat{a}^{\dagger}$ and $\hat{P} = (\hat{a} - \hat{a}^{\dagger})/i$, satisfying $[\hat{X}, \hat{P}] = 2i$ such that the vacuum variance equals unity (one shot-noise unit, $1\,\mathrm{SNU}$). In this convention, the complex displacement $\alpha$, mean photon number $\langle \hat{n} \rangle$, and optical phase $\phi$ of a coherent state are
\begin{equation}
\alpha = \frac{\langle \hat{X} \rangle + i\langle \hat{P} \rangle}{2}, \qquad
\langle \hat{n} \rangle = |\alpha|^2 = \frac{\langle \hat{X} \rangle^2 + \langle \hat{P} \rangle^2}{4}, \qquad
\phi = \operatorname{atan2}\!\left(\langle \hat{P} \rangle, \langle \hat{X} \rangle\right).
\label{eq:alpha}
\end{equation}
For balanced heterodyne detection, interfering the signal with a vacuum field at a $50$:$50$ beamsplitter scales the measured quadratures $(X_{\mathrm{het}}, P_{\mathrm{het}})$ normalized to the electronic-noise-subtracted local-oscillator (LO) shot-noise unit ($V_{\mathrm{SN}} = 1\,\mathrm{SNU}$) by $1/\sqrt{2}$ relative to the single-mode quadratures:
\begin{equation}
\langle X_{\mathrm{het}} \rangle = \frac{\langle \hat{X} \rangle}{\sqrt{2}} = \sqrt{2}\,\operatorname{Re}(\alpha), \qquad
\langle P_{\mathrm{het}} \rangle = \frac{\langle \hat{P} \rangle}{\sqrt{2}} = \sqrt{2}\,\operatorname{Im}(\alpha),
\label{eq:het_quadratures}
\end{equation}
where $\alpha = \sqrt{\eta}\,\alpha_{\mathrm{in}}$ denotes the detected coherent-state amplitude for optical detection efficiency $\eta(f)$, yielding a detected mean photon number of $\langle n_{\mathrm{het}} \rangle = (\langle X_{\mathrm{het}} \rangle^2 + \langle P_{\mathrm{het}} \rangle^2)/2$.

In this framework, we first validate the prepared states on representative setpoints using full maximum-likelihood (ML) quantum-state tomography, which reconstructs the density matrix without assuming Gaussianity, and then apply Gaussian phase-space reconstruction via direct, unconstrained estimation of the first and second quadrature moments across the full calibrated sweep (Section~\ref{subsec:phase_space}). Direct moment estimation supplies the exact observables required by CV-QKD security analyses, avoids Fock-space truncation at larger displacements, and prevents constrained physicality projections from positively biasing excess-noise estimates near the shot-noise boundary ($\xi = 0$).

\subsection{Shot-noise normalization and SI traceability}
\label{subsec:snu}

The total shutter-closed receiver noise variance acquired with the signal port blocked and the LO on is $V_{\mathrm{base}}(f) = V_{\mathrm{SN}}(f) + V_{\mathrm{el}}(f)$, where $V_{\mathrm{SN}}(f)$ is the pure LO shot-noise variance and $V_{\mathrm{el}}(f)$ is the electronic dark-noise variance measured with both optical ports blocked under identical gain, oscilloscope, and digital filtering settings. Subtracting $V_{\mathrm{el}}(f)$ isolates the pure shot-noise reference $V_{\mathrm{SN}}(f) = V_{\mathrm{base}}(f) - V_{\mathrm{el}}(f)$ ($1\,\mathrm{SNU}$), characterized by the shot-noise clearance $C(f) = 10\log_{10}[V_{\mathrm{base}}(f) / V_{\mathrm{el}}(f)]$ and normalized electronic noise $v_{\mathrm{el}}(f) = V_{\mathrm{el}}(f) / V_{\mathrm{SN}}(f)$. Normalizing the demodulated quadrature traces by $\sqrt{V_{\mathrm{SN}}}$ cancels static electronic preamplifier gain identically while separating the optical detection efficiency $\eta(f)$ from electronic noise. 

Because stationary electronic noise contributes $v_{\mathrm{el}}\,\mathrm{SNU}$ to each raw normalized variance without correlating orthogonal quadratures, the electronic-noise-subtracted variances are evaluated as
\begin{equation}
V_X = \operatorname{Var}(X_{\mathrm{het}}) - v_{\mathrm{el}}, \qquad
V_P = \operatorname{Var}(P_{\mathrm{het}}) - v_{\mathrm{el}}.
\label{eq:var_el_sub}
\end{equation}
For a shot-noise-limited coherent state, these satisfy $V_X \approx V_P \approx 1$. Together with the off-diagonal covariance $\operatorname{Cov}(X_{\mathrm{het}}, P_{\mathrm{het}})$ computed directly from the normalized traces, $V_X$ and $V_P$ form the $2 \times 2$ quadrature covariance matrix $V$.

SI traceability is established by combining calibrated optical-power standards with narrow-linewidth frequency-stabilized lasers of well-defined optical angular frequency $\omega_0 = 2\pi c / \lambda_0$, linking optical power $P$ within detection noise bandwidth $B$ directly to the mean photon number per mode via $\langle n \rangle = P / (\hbar\omega_0 B)$, where $\hbar$ is the reduced Planck constant. The reconstructed phase-space observables are thus directly traceable to calibrated optical power, optical frequency, optical detection efficiency $\eta(f)$, and the electronic-noise-subtracted shot-noise baseline, with Type~A and Type~B uncertainties evaluated in accordance with the GUM (Section~\ref{sec:methods} and Appendix~\ref{app:receiver_calibration}).


\section{Experimental setup}\label{sec:setup}

\begin{figure}[htbp]
    \centering
    \includegraphics[width=0.95\textwidth]{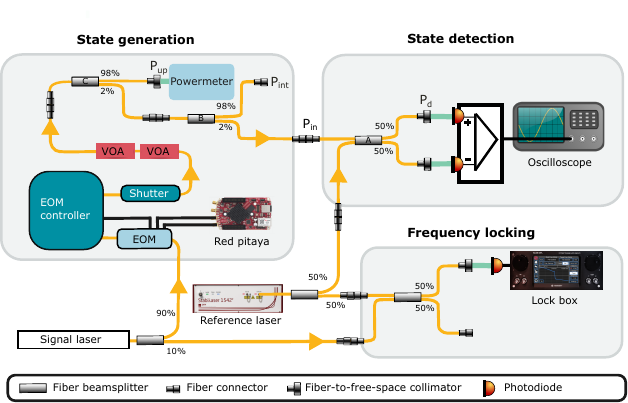}
    \caption{\textbf{Detailed fiber-optical testbed schematic for traceable state characterization.} The optical layout comprises the frequency-stabilized signal laser (NKT Photonics) and local oscillator reference (Stabi$\lambda$aser), dual variable optical attenuators (VOAs), an optical shutter for dark/shot-noise baseline acquisitions, and an electro-optic modulator (EOM) driven by baseband electrical $I$ and $Q$ signals from a Red Pitaya. Optical power is monitored via an upstream calibrated power meter ($P_{\mathrm{up}}$) at the 98\% port of a 98:2 fibre coupler (C), followed by a second 98:2 coupler (B) with an intermediate tap ($P_{\mathrm{int}}$) and a fibre interface ($P_{\mathrm{in}}$) separating state generation from state detection. The signal and local oscillator fields interfere on a 50:50 fibre beamsplitter (A, single-arm output $P_{\mathrm{d}}$) and are detected by a balanced heterodyne receiver before digitization, while carrier frequency stability is maintained via an offset phase-lock loop (Lock box).}
    \label{fig:schematic_diagram}
\end{figure}

The experimental setup, illustrated in Fig.~\ref{fig:schematic_diagram}, comprises three subsystems: coherent-state preparation (Alice), balanced heterodyne detection (Bob), and optical frequency stabilization. The system employs predominantly fibre-coupled optical components, with free-space coupling at the balanced receiver enabling independent characterization of optical losses and detection efficiencies. A DFM-developed Stabi$\lambda$aser, stabilized at $\lambda_0 = \qty{1542.38}{\nano\meter}$, serves as the local oscillator (LO), while an NKT Photonics X15 fibre laser provides the signal field. The relative optical frequency is stabilized using an offset phase-locked loop (Vescent D2-135 OPLS) operating in a separate interference arm, with feedback to the signal laser's piezoelectric transducer maintaining a pilot beat frequency of $f_p = \qty{10}{\mega\hertz}$. Two variable optical attenuators (VOAs) provide controlled attenuation of the signal field, while an optical shutter enables signal-blocked measurements for shot-noise and electronic-noise characterization. Optical power is monitored using a calibrated Thorlabs power meter (S122C), with metrological traceability supported by DFM's radiometric calibration chain. A NIST-developed InGaAs trap detector is employed as a working and transfer standard, enabling a bilateral comparison of optical-power measurements performed at DFM and the National Physical Laboratory (NPL). The measured responsivities agree within $0.35\,\%$, providing a validation of the radiometric reference \cite{bibRogersTrap2025}. Together with the calibrated optical transfer factors and photodiode quantum efficiency, this measurement chain provides the basis for SI-traceable photon-number determination.

\subsection{IQ modulation and drive electronics}
\label{subsec:iq_modulation}

The core of the coherent-state preparation subsystem is a dual-parallel Mach--Zehnder in-phase/quadrature (IQ) electro-optic modulator (iXblue), enabling independent control of the optical field amplitude and phase. The modulator is driven by analog $I$ and $Q$ signals generated using two synchronized Red Pitaya (STEMlab 125-14 PRO Gen~2) FPGA boards equipped with Click Shields. The primary board supplies the IQ modulation signals, while the secondary board provides a synchronized clock reference ($S_c$) for timebase synchronization of the digital oscilloscope (Keysight HD304MSO). The modulator generates an optical signal sideband at a heterodyne beat frequency of $f_s = 7\,\mathrm{MHz}$, separated by $\Delta f = 3\,\mathrm{MHz}$ from the phase-stabilized pilot tone at $f_p = 10\,\mathrm{MHz}$. Four-state quadrature phase-shift keying (QPSK) is implemented by preparing coherent states $\alpha_m = |\alpha|\exp(i\pi m/2)$, with $m \in \{0,1,2,3\}$, corresponding to nominal phases of $0^\circ$, $90^\circ$, $180^\circ$, and $270^\circ$. An automated sweep of the IQ drive amplitudes enables systematic characterization of coherent-state displacement and mean photon number.

\subsection{Balanced heterodyne detection and signal conditioning}
\label{subsec:heterodyne_path}

Following calibrated optical attenuation and transmission through a short fibre channel, the prepared coherent states enter the detection subsystem, where the signal field interferes with a frequency-offset local oscillator (LO) at a 3 dB (50:50) fibre coupler. The two output fields are directed to a low-noise balanced photoreceiver, where differential photodetection suppresses common-mode intensity fluctuations while preserving the heterodyne beat signal. The receiver output is conditioned using a bias tee (Mini-Circuits ZFBT-6GW+) and a high-pass filter (Dunestar 400-HPF), followed by a $30\,\mathrm{dB}$ low-noise voltage preamplifier (FEMTO DHPVA) before digitization. Digital down-conversion and orthogonal quadrature demodulation recover the complex optical field at the signal beat frequency $f_s = \qty{7}{\mega\hertz}$, with the phase-stabilized pilot tone at $f_p = \qty{10}{\mega\hertz}$ serving as an optical phase reference. The frequency-dependent optical detection efficiency is independently verified  using our previously established SI-traceable procedure \cite{bibHeterodyneSI}. Normalization to the electronic-noise-subtracted LO shot-noise reference, together with electronic-noise correction of the quadrature variances, enables quantitative phase-space reconstruction and uncertainty evaluation.

\section{Quantum state metrology: phase and amplitude}\label{sec:quantum_metrology}

Unless otherwise stated, all reported measurement uncertainties throughout this work are expanded uncertainties at coverage factor $k = 2$ (approximately \qty{95}{\percent} confidence level), evaluated in accordance with the GUM. Using the calibrated balanced heterodyne receiver, whose independent DC photodiode quantum efficiency of $\bar{\eta}_{\mathrm{PD}} = (86.7 \pm 1.3)\,\unit{\percent}$ is verified in situ by heterodyne efficiencies of $\eta_{\mathrm{het}}(f_{\mathrm{s}}) = (83.3 \pm 2.2)\,\unit{\percent}$ at \qty{7}{\mega\hertz} and $\eta_{\mathrm{het}}(f_{\mathrm{p}}) = (84.6 \pm 2.0)\,\unit{\percent}$ at \qty{10}{\mega\hertz} (shot-noise clearance exceeding \qty{14}{\deci\bel}) and an equivalent noise bandwidth of $B_{\mathrm{ENBW}} = \qty{0.8756}{\mega\hertz}$ (Appendix~\ref{app:receiver_calibration}), we characterize the optical coherent states generated by the IQ modulator across a 2D sweep covering four nominal QPSK phases ($0^\circ$, $90^\circ$, $180^\circ$, and $270^\circ$) and fourteen nominal amplitude setpoints corresponding to detected mean photon numbers from $\langle n_{\mathrm{het}} \rangle = 0.41$ to $4.62$ photons.

\subsection{Phase-space reconstruction}\label{subsec:phase_space}

\begin{figure}[htbp]
    \centering
    \includegraphics[width=\textwidth]{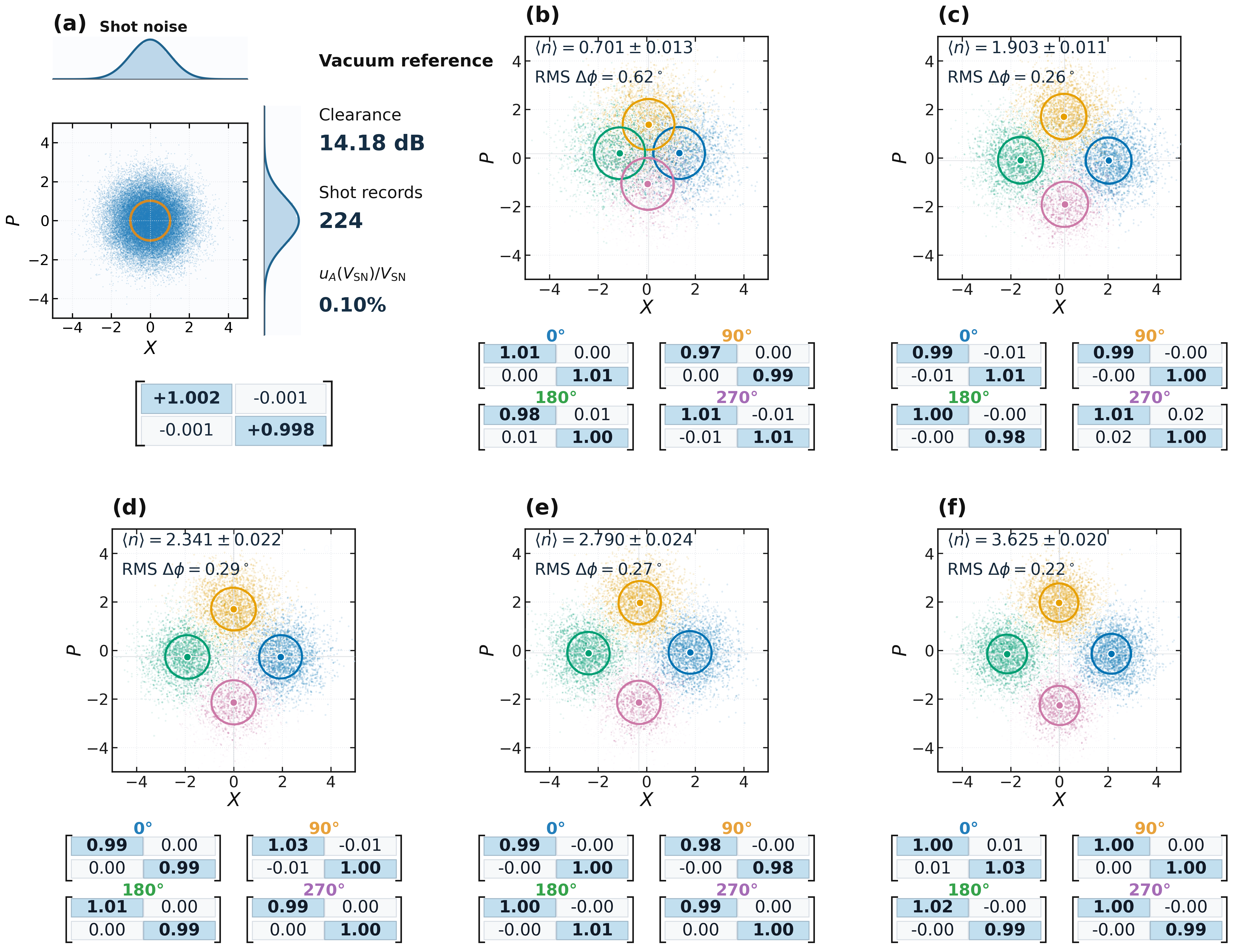}
    \caption{\textbf{Shot-noise-referenced phase-space reconstruction and covariance characterisation of IQ-modulated coherent states.}
    (a) Experimental vacuum reference reconstructed from 224 paired shot-noise measurements, showing the quadrature distribution,
    Gaussian marginal profiles, and electronic-noise-corrected covariance matrix.
    (b)--(f) Measured four-state QPSK constellations at detected mean photon numbers $\langle n_{\mathrm{het}}\rangle =
    0.701,\ 1.903,\ 2.341,\ 2.790,$ and $3.625$, respectively. Coloured points represent experimental heterodyne quadrature samples
    at phases of $0^\circ$, $90^\circ$, $180^\circ$, and $270^\circ$, with solid contours indicating the $1\sigma$ Gaussian covariance ellipses.
    Reconstructed photon numbers, RMS phase errors, and phase-resolved covariance matrices are shown. Photon-number uncertainties are
    Type~A standard uncertainties ($k=1$); covariance elements are in SNU.}
    \label{fig:reconstruction}
\end{figure}

Figure~\ref{fig:reconstruction} presents the shot-noise-referenced phase-space reconstruction and covariance characterization of IQ-modulated coherent states. Figure~\ref{fig:reconstruction}(a) shows the experimental vacuum reference reconstructed from paired local-oscillator-on shot-noise measurements, together with the measured quadrature distributions and their Gaussian marginal fits. Electronic noise is independently characterized under matched receiver and digital filtering conditions and subtracted at the variance level, both in establishing the shot-noise normalization scale $V_{\mathrm{SN}}$ and in estimating the quadrature covariance
elements. Because these shutter-closed records also define the shot-noise normalization scale, the resulting diagonal covariance elements of $V_X = 1.002\,\mathrm{SNU}$ and $V_P = 0.998\,\mathrm{SNU}$ are partly self-referential and primarily verify the consistency of the normalization, electronic-noise correction, and quadrature isotropy. Complementary validation is provided by held-out shot-noise measurements and by the comparison of the reconstructed photon numbers with the independently calibrated radiometric reference (Section~\ref{subsec:photon_number}, Fig.~\ref{fig:photon_number_calibration}). The measured shot-noise clearance of \qty{14.2}{\deci\bel} and relative Type~A repeatability uncertainty of approximately $0.10\,\%$ support the stability and reproducibility of the shot-noise reference used for subsequent coherent-state
reconstruction. 

\begin{figure}[htbp]
    \centering
    \includegraphics[width=\textwidth]{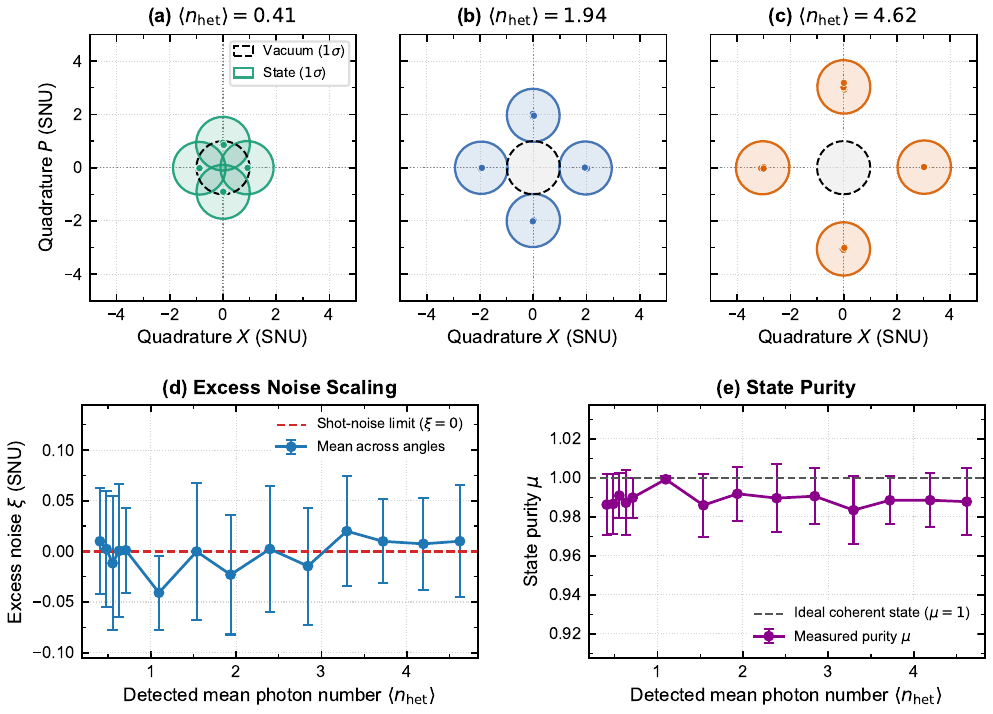}
    \caption{\textbf{Experimental characterization of IQ-modulated coherent states.}
    \textbf{(a)--(c)} Reconstructed coherent states in the optical $X$--$P$ phase space (in SNU) after global phase-frame alignment at three representative detected mean photon numbers ($\langle n_{\mathrm{het}} \rangle = 0.41$, $1.94$, and $4.62$), showing the $1\sigma$ shot-noise vacuum limit (dashed black circle) and measured $1\sigma$ state covariance contours (solid shaded ellipses).
    \textbf{(d)} Angle-averaged excess noise $\xi$ as a function of detected mean photon number $\langle n_{\mathrm{het}} \rangle$ ($\pm 2\sigma$ Type~A error bars, $k = 2$), remaining consistent with the shot-noise limit ($\xi = 0$, dashed red line) across the sweep.
    \textbf{(e)} Reconstructed state purity $\mu$ versus $\langle n_{\mathrm{het}} \rangle$ (purple circles, $\pm 2\sigma$ Type~A error bars, $k = 2$), remaining close to the ideal coherent-state limit ($\mu = 1$, dashed gray line).}
    \label{fig:cv_qkd_metrics}
\end{figure}

Figures~\ref{fig:reconstruction}(b)--(f) show five representative four-state QPSK constellations at reconstructed detected mean photon numbers ranging from $\langle n_{\mathrm{het}}\rangle=0.701$ to $3.625$. The heterodyne reconstruction explicitly accounts for the additional vacuum contribution inherent to the simultaneous measurement of conjugate quadratures through the adopted phase-space and photon-number normalization conventions. The experimentally measured quadrature distributions exhibit progressively increasing coherent displacements while retaining approximately circular fluctuations consistent with the shot-noise limit. The corresponding phase-resolved, electronic-noise-corrected heterodyne covariance matrices remain close to the vacuum reference, with diagonal elements near unity and small off-diagonal correlations, indicating low additional quadrature noise and minimal cross-quadrature coupling over the investigated modulation range. Importantly, no normalization based on the measured coherent-state variance is applied, thereby preserving genuine deviations from the shot-noise reference. To assess the consistency of the reconstructed optical states, we employ two complementary approaches. Maximum-likelihood (ML) quantum-state tomography uses an iterative diluted $R\rho R$ algorithm \cite{Rehacek2007} to reconstruct a physical density matrix from the measured heterodyne statistics without imposing a Gaussian-state model. In parallel, Gaussian phase-space reconstruction estimates the optical displacement, phase, coherent-displacement photon number, and covariance matrix from the unconstrained first and second quadrature moments \cite{Weedbrook2012}. The two approaches exhibit close agreement across the five displayed constellations, with the photon-number distribution overlap $F_{\mathrm{diag}} = \sum_{n} \sqrt{p_n^{\mathrm{ML}}\,p_n^{\mathrm{G}}}$ ranging from $0.9826$ to $0.9905$ and the normalized Husimi phase-space overlap $Q$, quantifying the similarity between their phase-space $Q$-functions on a $[0,1]$ scale, ranging from $0.9974$ to $0.9984$. These complementary metrics quantify agreement in the photon-number distributions and phase-space representations, respectively, rather than the full quantum-state fidelity. The results demonstrate the consistency of the Gaussian description with the complementary ML reconstruction and support its use for efficient, quantitative characterization of coherent-state preparation, while retaining ML tomography as a model-independent approach for investigating potential deviations from Gaussian behavior. The corresponding angle-averaged excess noise $\xi$ and state purity $\mu$ across all fourteen amplitude levels are shown in Figs.~\ref{fig:cv_qkd_metrics}(d) and~(e) and analyzed in Section~\ref{subsec:quadrature_noise}.

\subsection{Amplitude and photon-number metrology}\label{subsec:photon_number}

\begin{figure}[htbp]
    \centering
    \includegraphics[width=0.85\linewidth]{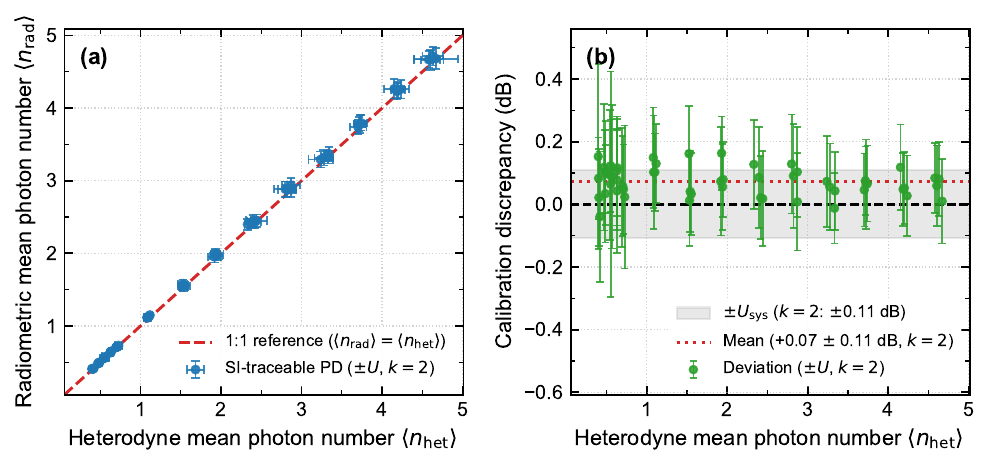}
    \caption{\textbf{Traceable cross-validation of the photon-number scale.} \textbf{(a)}~Radiometrically inferred mean photon number $\langle n_{\mathrm{rad}} \rangle$ [Eq.~(\ref{eq:n_radiometric}), blue circles, mean over $N=4$ angles per realization] versus the electronic-noise-subtracted heterodyne mean photon number $\langle n_{\mathrm{het}} \rangle$, compared against the $1:1$ reference line ($\langle n_{\mathrm{rad}} \rangle = \langle n_{\mathrm{het}} \rangle$, dashed red line). \textbf{(b)}~Relative calibration discrepancy $10\log_{10}(\langle n_{\mathrm{rad}} \rangle / \langle n_{\mathrm{het}} \rangle)$ across the sweep, yielding a mean offset of $+0.07 \pm 0.11\,\unit{\deci\bel}$ ($k = 2$, dotted red line). Error bars denote expanded uncertainties ($k = 2$, approximately \qty{95}{\percent} confidence level) propagated in accordance with the GUM (Table~\ref{tab:receiver_uncertainty}), and the shaded region in (b) indicates the systematic expanded uncertainty band ($\pm U_{\mathrm{sys}} = \pm\qty{0.11}{\deci\bel}$, $k = 2$).}
    \label{fig:photon_number_calibration}
\end{figure}

To cross-validate the heterodyne photon-number scale against an independent SI-traceable radiometric chain, we combine the calibrated upstream power $P_{\mathrm{up}}$, the single-arm optical transfer factor $\gamma = P_{\mathrm{d}} / P_{\mathrm{up}} = (1.325 \pm 0.023) \times 10^{-4}$ measured from the upstream tap to one output port of the 50:50 balanced coupler (see Fig.~\ref{fig:schematic_diagram}), and the independently calibrated bare photodiode quantum efficiency $\bar{\eta}_{\mathrm{PD}} = (86.7 \pm 1.3)\,\%$ (Appendix~\ref{app:receiver_calibration}). Because $P_{\mathrm{d}}$ is referenced to a single output port of the balanced 50:50 coupler, the total signal power incident across both photodiodes is $P_{\mathrm{sig,det}} = 2 P_{\mathrm{d}} = 2\gamma P_{\mathrm{up}}$, and the coupler insertion loss is absorbed directly into $\gamma$. Since the same receiver detects both the \qty{7}{\mega\hertz} quantum sideband ($f_{\mathrm{s}}$) and \qty{10}{\mega\hertz} pilot ($f_{\mathrm{p}}$) tones with a uniform RF response (Appendix~\ref{app:receiver_calibration}), the common detection efficiency cancels when converting the measured RF tone powers $P_{\mathrm{RF,s}}$ and $P_{\mathrm{RF,p}}$ into the optical sideband fraction $P_{\mathrm{RF,s}}/(P_{\mathrm{RF,p}} + P_{\mathrm{RF,s}})$, while $\bar{\eta}_{\mathrm{PD}}$ enters explicitly as the overall detection-efficiency multiplier for the total detected single-sideband optical power:
\begin{equation}
    P_{\mathrm{quantum}}
    = 2\,\bar{\eta}_{\mathrm{PD}}\,\gamma\,P_{\mathrm{up}}
    \left(
        \frac{P_{\mathrm{RF,s}}}{P_{\mathrm{RF,p}} + P_{\mathrm{RF,s}}}
    \right),
    \label{eq:measurement_model}
\end{equation}
where $P_{\mathrm{RF,s}}$ and $P_{\mathrm{RF,p}}$ are the demodulated RF tone powers at $f_{\mathrm{s}}$ and $f_{\mathrm{p}}$. Because coherent digital down-conversion around $f_{\mathrm{s}}$ folds both upper and lower noise sidebands into the baseband filter passband (one-sided equivalent noise bandwidth $B_{\mathrm{LP}} = \qty{0.8756}{\mega\hertz}$), the two-sided RF equivalent noise bandwidth is $B_{\mathrm{RF}} = 2 B_{\mathrm{LP}} = \qty{1.7512}{\mega\hertz}$, yielding the radiometrically inferred detected mean photon number
\begin{equation}
    \langle n_{\mathrm{rad}} \rangle
    = \frac{P_{\mathrm{quantum}}}{\hbar\omega_0 B_{\mathrm{RF}}}
    = \frac{\bar{\eta}_{\mathrm{PD}}\,\gamma\,P_{\mathrm{up}}}{\hbar\omega_0 B_{\mathrm{LP}}}
    \left(
        \frac{P_{\mathrm{RF,s}}}{P_{\mathrm{RF,p}} + P_{\mathrm{RF,s}}}
    \right).
    \label{eq:n_radiometric}
\end{equation}
Figure~\ref{fig:photon_number_calibration} compares the heterodyne-reconstructed mean photon number $\langle n_{\mathrm{het}} \rangle$, evaluated directly in shot-noise units from the digitized oscilloscope traces without efficiency rescaling, with the radiometrically inferred detected photon number $\langle n_{\mathrm{rad}} \rangle$ from Eq.~(\ref{eq:n_radiometric}). Across the investigated dynamic range, the two scales exhibit linear $1$:$1$ scaling with a mean calibration discrepancy of $+0.07 \pm 0.11\,\unit{\deci\bel}$ ($+1.6 \pm 2.8\,\%$), well within the systematic uncertainty band and with all individual uncertainty bounds overlapping $0\,\unit{\deci\bel}$. Propagating the calibrated receiver and radiometric uncertainties in accordance with the GUM (Appendix~\ref{app:receiver_calibration}, Table~\ref{tab:receiver_uncertainty}) yields a median expanded relative uncertainty of $U = 3.33\,\%$. Its shared systematic component $U_{\mathrm{sys}} = 2.50\,\%$ ($\pm\qty{0.11}{\deci\bel}$) arises from the three fixed calibration constants applied across the sweep, namely the optical transfer factor $\gamma$ ($1.77\,\%$), the calibrated bare photodiode quantum efficiency $\bar{\eta}_{\mathrm{PD}}$ ($1.52\,\%$), and the upstream power-meter calibration ($0.90\,\%$). The remaining contribution to $U$ comes from the point-to-point statistical variation (median standard error of the mean across the four QPSK phases) of the measured RF sideband-to-pilot power ratio ($2.16\,\%$).

\subsection{Phase accuracy, electrical isolation, and stability}\label{subsec:phase_accuracy}

After removing the static differential optical path offset $\phi_0$ via a single global phase rotation across the dataset ($\phi_{\mathrm{meas}} = \phi_{\mathrm{raw}} - \phi_0$), Figs.~\ref{fig:cv_qkd_metrics}(a)--(c) confirm the four-fold rotational symmetry and quadrature orthogonality of the four modulation states, indicating low IQ amplitude imbalance and negligible bias-induced phase skew across the sweep. Short-term phase repeatability, quantified by the circular phase standard deviation $\sigma_\phi$ evaluated at each commanded modulation angle, remains tightly bounded between approximately $0.40^\circ$ and $0.55^\circ$ across all four states.

\begin{figure}[htbp]
    \centering
    \includegraphics[width=\textwidth]{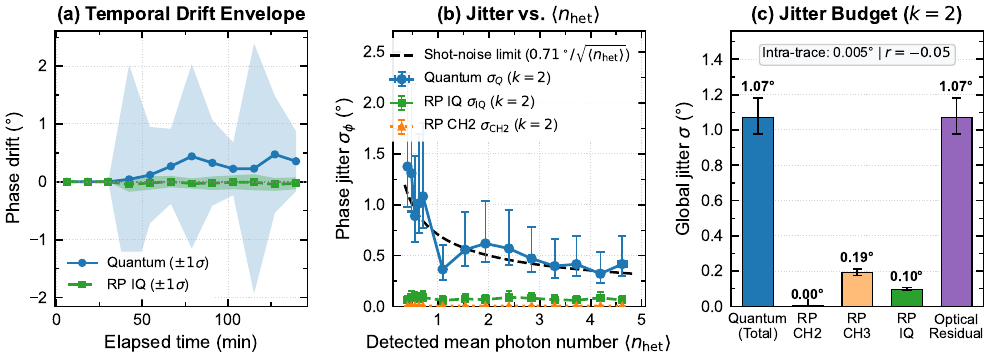}
    \caption{\textbf{Comparison of reconstructed quantum phase jitter and Red Pitaya electrical drive stability across a 145-minute 2D sweep.}
    \textbf{(a)} Temporal phase-drift envelope of the reconstructed coherent states (blue circles, mean $\pm 1\sigma$ shaded band) compared against the simultaneously monitored Red Pitaya combined IQ electrical drive referenced to the Click-Shield-locked local oscillator (CH2/CH3 vs.\ CH4; green squares, mean $\pm 1\sigma$).
    \textbf{(b)} Pooled quantum phase jitter $\sigma_Q$ across the four modulation angles (blue circles) versus detected mean photon number $\langle n_{\mathrm{het}} \rangle$, compared with the theoretical shot-noise scaling $0.71^\circ/\sqrt{\langle n_{\mathrm{het}} \rangle}$ (dashed black curve), alongside the amplitude-independent electrical floors of the combined IQ drive ($\sigma_{\mathrm{IQ}}$, green squares) and $I$-channel monitor ($\sigma_{\mathrm{CH2}}$, orange triangles).
    \textbf{(c)} Global phase-jitter budget comparing total quantum jitter ($1.07^\circ$), individual Red Pitaya $I$ ($0.004^\circ$, displayed as $0.00^\circ$) and $Q$ ($0.19^\circ$) channels, combined IQ drive ($0.10^\circ$), and the electrically compensated optical residual ($1.07^\circ$). The low intra-trace electrical jitter ($0.005^\circ$) and negligible correlation ($r = -0.05$) confirm that the RF modulation electronics contribute less than $1\,\%$ of the total observed quantum phase variance. Shaded bands in (a) denote the $\pm 1\sigma$ within-bin trace dispersion, while error bars in (b) and (c) represent exact $\chi^2$ confidence intervals on the sample standard deviations ($\nu = 223$ globally) at coverage factor $k = 2$ (\qty{95.4}{\percent} confidence level).}
    \label{fig:rp_phase_jitter}
\end{figure}

To evaluate longer-term temporal stability and isolate electrical drive instabilities from optical phase drift and fundamental detection noise, all four oscilloscope channels were acquired synchronously over identical $\qty{3.125}{\milli\second}$ capture windows ($\qty{10}{MSa}$ at $\qty{3.2}{GSa/s}$) throughout the 145-minute 2D sweep: channel~1 recorded the optical heterodyne signal (paired with shutter-closed LO-on baselines), while channels~2 and~3 monitored the Red Pitaya $I$ and $Q$ outputs against the Click-Shield-locked electrical local oscillator reference on channel~4 (Fig.~\ref{fig:rp_phase_jitter}). Within individual $\qty{3.125}{\milli\second}$ acquisitions, the intra-trace electrical phase jitter remained at $0.005^\circ$ ($\qty{0.09}{\milli\radian}$).

Across the full sweep, inter-trace phase drifts relative to each state's initial ($t = 0$) acquisition yielded $\sigma_{\mathrm{CH2}} = 0.004^\circ$ (displayed as $0.00^\circ$ in Fig.~\ref{fig:rp_phase_jitter}(c)) for the $I$ channel and $\sigma_{\mathrm{CH3}} = 0.19^\circ$ ($k=2$ interval: $0.18^\circ$ to $0.21^\circ$) for the $Q$ channel, where a discrete $0.34^\circ$ two-level toggle produces relative steps of $0^\circ$ and $\pm 0.34^\circ$.

By comparison, the reconstructed quantum state phase exhibited a global standard deviation of $\sigma_Q = 1.07^\circ$ ($\qty{18.7}{\milli\radian}$; $k=2$ interval: $0.98^\circ$ to $1.18^\circ$). Across detected mean photon numbers from $\langle n_{\mathrm{het}} \rangle = 0.41$ to $4.62$, the phase jitter tracked the trace-averaged heterodyne shot-noise limit $\sigma_{\phi,\mathrm{SN}} = (2\sqrt{\langle n_{\mathrm{het}} \rangle B_{\mathrm{ENBW}} T_{\mathrm{eff}}})^{-1} = 0.71^\circ/\sqrt{\langle n_{\mathrm{het}} \rangle}$ ($T_{\mathrm{eff}} = \qty{1.875}{\milli\second}$, $B_{\mathrm{ENBW}} = \qty{0.8756}{\mega\hertz}$; Fig.~\ref{fig:rp_phase_jitter}(b)). Furthermore, $\sigma_Q$ showed negligible linear correlation with the electrical drive ($r = -0.05$), and subtracting the monitored electrical drift leaves the residual optical phase jitter unchanged at $\sigma_{\mathrm{opt}} = 1.07^\circ$ ($k=2$ interval: $0.98^\circ$ to $1.18^\circ$). Consequently, the Red Pitaya modulation and clock-synchronization electronics contribute less than $1\,\%$ of the total observed quantum phase variance ($\sigma_{\mathrm{IQ}}^2 / \sigma_Q^2 = 0.84\,\%$), confirming that phase uncertainty across the sweep is governed primarily by quantum shot noise, with only minor slow optical path drift ($\lesssim 0.5^\circ$ in the ensemble mean) over the 145-minute acquisition rather than RF drive jitter.

\subsection{Quadrature noise, excess noise, and state purity}\label{subsec:quadrature_noise}

To assess whether state preparation introduces amplitude-dependent technical noise or quadrature cross-coupling, we evaluate the angle-averaged excess noise $\xi$ and state purity $\mu = 1/\sqrt{\det V}$ across all fourteen detected photon levels. As shown in Fig.~\ref{fig:cv_qkd_metrics}(d), the excess noise remains centered on the ideal shot-noise limit ($\xi = 0$, dashed red line) across the entire sweep from $0.41$ to $4.62$ photons, with all $\pm 2\sigma$ Type~A realization uncertainty bars ($\approx \pm 0.05$ to $0.10\,\mathrm{SNU}$) overlapping zero and no systematic upward trend at higher optical displacements. Within this $\pm 0.05\text{--}0.10\,\mathrm{SNU}$ direct measurement resolution, no excess noise is observed from modulator intensity fluctuations, residual carrier leakage, or detector saturation over the investigated operating range.

Consistent with the near-zero excess noise, Fig.~\ref{fig:cv_qkd_metrics}(e) shows that the reconstructed state purity remains flat near unity ($\mu \approx 0.98\text{--}1.00$, dashed gray line, with $\pm 2\sigma$ Type~A error bars overlapping unity) throughout the photon-number sweep, within the combined statistical dispersion and baseline normalization uncertainty (Appendix~\ref{app:receiver_calibration}). Together with the circular $1\sigma$ covariance contours in Figs.~\ref{fig:cv_qkd_metrics}(a)--(c), these results verify that the prepared optical fields closely approximate pure, shot-noise-limited coherent states with negligible quadrature covariance $\operatorname{Cov}(X_{\mathrm{het}}, P_{\mathrm{het}})$.

\section{Discussion}
\label{sec:discussion}

\subsection{Metrological accuracy, uncertainty limits, and hardware diagnostics}

The cross-validation results demonstrate that an SI-traceable radiometric chain can be directly linked to electronic-noise-subtracted heterodyne reconstruction down to the sub-photon regime ($\langle n_{\mathrm{het}} \rangle = 0.41$ to $4.62$), yielding linear $1$:$1$ scaling with a mean calibration offset of $+1.6 \pm 2.8\,\%$ ($+0.07 \pm 0.11\,\unit{\deci\bel}$). Each individual uncertainty bound overlaps $0\,\unit{\deci\bel}$ and the mean offset lies well inside the systematic uncertainty envelope ($\pm U_{\mathrm{sys}} = \pm\qty{0.11}{\deci\bel}$), confirming full agreement between the heterodyne and radiometric scales with no statistically significant calibration bias.

In the GUM budget (Table~\ref{tab:receiver_uncertainty}), preamplifier gain cancels identically and the calibrated photodiode quantum efficiency $\bar{\eta}_{\mathrm{PD}}$ cancels inside the RF sideband-to-pilot power ratio, leaving the median expanded uncertainty ($U = 3.33\,\%$) governed by the statistical sideband-to-pilot power ratio dispersion ($2.16\,\%$), the optical transfer factor $\gamma$ ($1.77\,\%$), and $\bar{\eta}_{\mathrm{PD}}$ ($1.52\,\%$).

Synchronous digitization of the optical signal and Red Pitaya $I$/$Q$ drive waveforms further confirms that the global quantum phase jitter ($\sigma_Q = 1.07^{+0.11}_{-0.09}\,^\circ$) is governed by the trace-averaged heterodyne shot-noise limit ($0.71^\circ/\sqrt{\langle n_{\mathrm{het}} \rangle}$) and slow residual optical path drift, while modulation and clock electronics contribute less than $1\,\%$ of the phase variance ($\sigma_{\mathrm{IQ}} = 0.10^{+0.01}_{-0.01}\,^\circ$, $r = -0.05$). Equally important for hardware auditing, channel-resolved electrical monitoring uncovered a $0.34^\circ$ two-level toggle on the $Q$ drive arm that was completely masked beneath the optical shot-noise floor, underscoring the value of separating electrical drive instabilities from optical drift and quantum detection noise.

\subsection{Implications for CV-QKD and operational scope}

Correcting for the photodiode quantum efficiency ($\bar{\eta}_{\mathrm{PD}} = 86.7\,\%$), the validated
photon-number range corresponds to $\langle n_{\mathrm{det}} \rangle =\langle n_{\mathrm{het}} \rangle /
\bar{\eta}_{\mathrm{PD}} \approx 0.47$--$5.33$, covering regimes relevant to discrete-modulation CV-QKD
\cite{bibDMComposable2025,bibKanitscharFiniteSize2023}. The median expanded photon-number uncertainty of
$3.33\,\%$ ($k=2$) and radiometric agreement of $+1.6 \pm 2.8\,\%$ provide a quantitative basis for
constraining uncertainties in modulation variance, coherent-state overlaps, and security-relevant parameter
estimation within device-aware security frameworks \cite{bibDeviceCharacterizationSecurity2026,
bibPracticalQKDProofs2026}. The four-fold phase symmetry and quadrature statistics consistent with the shot-noise limit
(Fig.~\ref{fig:cv_qkd_metrics}) support the coherent-state model underlying discrete-modulation CV-QKD security
analyses \cite{bibModLeakage2022,bibKanitscharFiniteSize2023}. Although direct excess-noise measurements are limited to
a resolution of approximately $0.05$--$0.10\,\mathrm{SNU}$, the small-angle approximation
$\xi_{\mathrm{phase}} \approx 2\langle n \rangle \sigma_\phi^2$ \cite{bibLaudenbachCVQKD} yields an estimated phase-induced
excess noise of $7.0 \times 10^{-4}\,\mathrm{SNU}$ at $\langle n \rangle = 1$, conservatively attributing the
entire measured phase variance ($\sigma_Q = 1.07^\circ$) to optical phase fluctuations. The corresponding estimate
from the electrical IQ phase variance is approximately $6 \times 10^{-6}\,\mathrm{SNU}$. Independent characterization of the electronic noise ($v_{\mathrm{el}} \approx 0.04\,\mathrm{SNU}$) and optical detection efficiency $\eta(f)$ provides receiver parameters relevant to trusted-detector models \cite{bibLaudenbachCVQKD}. Furthermore, defining the fibre interface $P_{\mathrm{in}}$
(Fig.~\ref{fig:schematic_diagram}) as a calibrated reference plane enables separate transmitter and receiver
characterization through the optical transfer ratios $P_{\mathrm{in}}/P_{\mathrm{int}}$ and $P_{\mathrm{d}}/P_{\mathrm{in}}$ (Appendix~\ref{subsec:power_traceability}). The present framework addresses quasi-static, narrowband coherent-state preparation and detection rather than system-level QKD security. The phase-induced excess-noise estimates complement, but do not replace, direct noise measurements. Extension to operational CV-QKD requires additional characterization of transmitter and receiver
imperfections, their correlations, and the associated finite-size security parameters.

\subsection{Outlook}
\label{subsec:outlook}

Advancing traceable quantum-state metrology from laboratory validation to broader certification relies on continued collaboration among National Metrology Institutes (NMIs). In the present work, combining a NIST-developed InGaAs trap transfer standard, primary near-infrared (NIR) calibration at NPL, and bilateral scale comparison and heterodyne integration at DFM established $\qty{1542}{\nano\meter}$ radiometric agreement within $0.2\text{--}0.35\,\%$ without requiring identical primary infrastructure at every participating laboratory. Building on this inter-NMI framework, transitioning from intermediate visible-to-NIR thermopile transfer chains toward direct NIR cryogenic-radiometer calibration at $\qty{1542}{\nano\meter}$ could bypass the intermediate step and reduce NIR power-meter and photodiode calibration uncertainties toward the $\sim 0.1\,\%$ level. Combined with permanent fusion-spliced fiber transfer paths to reduce coupling dispersion in $\gamma$, such primary-level refinements could further lower the systematic radiometric uncertainty floor while enabling direct bilateral NIR comparisons across institutes.

Beyond primary radiometry, extending this traceable framework from narrowband, quasi-static QPSK states ($B_{\mathrm{ENBW}} = \qty{0.8756}{\mega\hertz}$) to gigahertz-baud symbol streams and higher-order constellations will require calibrated wideband electro-optic modulator response, inter-symbol interference characterization, and receiver transimpedance roll-off metrology, integrated with real-time carrier recovery \cite{bibIQCVQKD,bibCarrierRecovery} and live QKD post-processing \cite{bibPracticalQKDProofs2026,bibKanitscharFiniteSize2023}. Coordinated inter-NMI round-robin comparisons using portable trap transfer standards and reference receivers can further support reproducibility across laboratories and inform harmonized test protocols within CEN--CENELEC JTC~22, IEC/ISO JTC~3, and ETSI QKD standardization bodies, supplying audited physical inputs for composable security proofs \cite{bibDeviceCharacterizationSecurity2026,bibTraceableCVQKD2026}.

\section{Conclusion}
\label{sec:conclusion}

We have established and experimentally validated an SI-traceable metrological framework for characterizing IQ-modulated optical coherent states using calibrated balanced heterodyne detection and independent optical radiometry. Combining an upstream radiometric power reference, a calibrated optical transfer factor $\gamma=(1.325\pm0.023)\times10^{-4}$, and a calibrated bare photodiode quantum efficiency of
$\bar{\eta}_{\mathrm{PD}}=(86.7\pm1.3)\%$, we reconstructed four-state QPSK coherent states across detected mean photon numbers ranging from 0.41 to 4.62 photons per effective temporal mode. Complementary in-situ receiver characterization yielded effective heterodyne detection efficiencies of $(83.3\pm2.2)\%$ at 7 MHz and $(84.6\pm2.0)\%$ at 10 MHz. All stated calibration uncertainties are expanded uncertainties with $k=2$. Cross-validation between heterodyne reconstruction and SI-traceable radiometry demonstrated linear photon-number scaling with a mean relative calibration discrepancy of $+1.6\pm2.8\%$ and a median expanded radiometric photon-number uncertainty of $3.33\%$. The reconstructed quadrature statistics were consistent with shot-noise-limited coherent states within the experimental resolution. Complementary Gaussian and maximum-likelihood reconstructions demonstrated close agreement in their photon-number distributions and phase-space representations. Synchronous electrical and optical measurements yielded a reconstructed optical phase standard deviation of $\sigma_Q=1.07^{+0.11}_{-0.09}\,{}^\circ$, with the measured electrical IQ phase variance accounting for less than 1\% of the observed optical phase variance in magnitude. These measurements demonstrate the complementary value of electrical monitoring and calibrated optical characterization for identifying implementation
imperfections.

By linking electrical modulation settings, phase-space observables, and SI-traceable radiometric measurements within a consistent metrological framework, this work provides a quantitative methodology for characterizing coherent-state transmitters and receivers operating near the quantum noise limit. The approach provides experimentally characterized parameters relevant to device-aware CV-QKD security analyses and establishes a foundation for broader applications in coherent optical communications, quantum sensing, interlaboratory benchmarking, and international quantum technology standardization.

\section{Methods}\label{sec:methods}

\subsection{Optical alignment and acquisition}

The fiber-optical system uses polarization-maintaining fibers at every stage, ensuring maximum overlap between the signal and local-oscillator fields at the balanced receiver. For each programmed IQ amplitude and phase setting, repeated heterodyne time traces are acquired under identical receiver and oscilloscope settings. Shutter-closed LO-on baseline acquisitions and upstream optical-power readings are recorded alongside the signal traces to track the effective shot-noise reference and optical-power stability.

\subsection{Digital heterodyne processing}

The digitized receiver voltage traces are processed numerically to track the heterodyne intermediate beat frequencies and recover the complex baseband field quadratures. Digital down-conversion is performed at the measured beat frequency, followed by zero-phase fourth-order Butterworth bandpass filtering ($f_{\mathrm{HP}} = \qty{20.0}{\kilo\hertz}$, $f_{\mathrm{LP}} = \qty{1.0}{\mega\hertz}$, equivalent noise bandwidth $B_{\mathrm{ENBW}} = \qty{0.8756}{\mega\hertz}$). The independently characterized LO-off electronic dark-noise variance $V_{\mathrm{el}}(f)$ is subtracted from the shutter-closed LO-on baseline $V_{\mathrm{base}}(f)$ to isolate the pure LO shot-noise reference $V_{\mathrm{SN}}(f) = V_{\mathrm{base}}(f) - V_{\mathrm{el}}(f)$ ($1\,\mathrm{SNU}$). The demodulated quadratures are normalized by $\sqrt{V_{\mathrm{SN}}}$, and the state displacement vector and $2 \times 2$ covariance matrix are evaluated directly using unbiased empirical sample means, electronic-noise-subtracted variances [Eq.~(\ref{eq:var_el_sub})], and empirical covariance without constrained projection. Identical filtering and demodulation parameters are applied to all signal, shutter-closed baseline, dark-noise, and efficiency-calibration traces to avoid analysis-dependent shifts in normalization.

\subsection{Photon-number reconstruction}

The detected coherent-state displacement and mean photon number are reconstructed directly from the normalized heterodyne quadrature amplitudes $(X_{\mathrm{het}}, P_{\mathrm{het}})$ without efficiency rescaling:
\begin{equation}
\langle n_{\mathrm{het}} \rangle
= \frac{\langle X_{\mathrm{het}} \rangle^2 + \langle P_{\mathrm{het}} \rangle^2}{2}.
\end{equation}
This oscilloscope-derived photon-number scale is cross-validated against the independent radiometric prediction $\langle n_{\mathrm{rad}} \rangle$ [Eq.~(\ref{eq:n_radiometric})], which combines the SI-traceable upstream optical power $P_{\mathrm{up}}$, the optical transfer factor $\gamma$, the calibrated bare photodiode quantum efficiency $\bar{\eta}_{\mathrm{PD}}$, and the demodulated RF sideband-to-pilot power ratio.

\subsection{Uncertainty evaluation}

Combined standard uncertainties ($k=1$) and expanded uncertainties ($k=2$) are evaluated in accordance with the Guide to the Expression of Uncertainty in Measurement (GUM) by propagating the calibrated receiver uncertainty budget (Appendix~\ref{app:receiver_calibration}, Table~\ref{tab:receiver_uncertainty}) together with the Type~A statistical dispersion across repeated acquisitions. The primary input contributions comprise the Type~B optical power meter response calibration ($u_{\mathrm{cal}}$), the combined Type~A/B optical transfer factor ($\gamma$) and calibrated photodiode quantum efficiency ($\bar{\eta}_{\mathrm{PD}}$), and the Type~A dispersion of the RF sideband-to-pilot power partition ratio ($u_{R,\mathrm{elec}}$). Static electronic preamplifier gain cancels in the baseline normalization, wavelength uncertainty from the stabilized lasers is negligible, and $\bar{\eta}_{\mathrm{PD}}$ cancels identically inside the RF sideband-to-pilot ratio $P_{\mathrm{RF,s}}/(P_{\mathrm{RF,p}} + P_{\mathrm{RF,s}})$. Sensitivity coefficients derived from Eqs.~(\ref{eq:alpha})--(\ref{eq:het_quadratures}) propagate input uncertainties to $|\alpha|$, $\langle n \rangle$, $\phi$, $V_X$, and $V_P$.

\subsection{Statistical analysis}

Each coherent-state amplitude and QPSK phase setting is measured across repeated independent acquisitions. Central values are computed from the ensemble of independent records; sample standard deviations quantify single-trace repeatability, while the standard error of the mean quantifies the statistical uncertainty of realization averages (such as four-angle phase averages used to suppress residual carrier leakage).

\backmatter

\bmhead{Acknowledgements}
The authors gratefully acknowledge Ole Stender Nielsen (Danish Fundamental Metrology, DFM) for the design, development, and fabrication of the balanced detector used in this work, and James Felix (National Physical Laboratory, NPL) who calibrated the InGaAs trap reference detector at NPL.

\section*{Declarations}

\begin{itemize}

\item \textbf{Funding:}
This work was supported by the Danish Agency for Science and Higher Education and Innovation Fund Denmark through the CyberQ project (Grant No.~3200-00035B) and the QGRID project (Grant No.~5364-00008B). L.A. and C.J.C. acknowledge funding from the UK government through the UK national quantum technologies programme.

\item \textbf{Competing interests:}
The authors declare no competing interests.

\item \textbf{Data availability:}
The experimental datasets generated and analysed during this study are available from the corresponding authors upon reasonable request.

\item \textbf{Code availability:}
The software developed for heterodyne signal processing, phase-space reconstruction, and uncertainty analysis is available from the corresponding authors upon reasonable request.

\item \textbf{Author contributions:}
Y.M., L.C.C.P.F., and M.L. conceived and designed the experiment. Y.M. and L.C.C.P.F., with contributions from M.L., developed and assembled the experimental setup and implemented the measurement procedures. Y.M., L.A., J.B.C., J.H.L., and L.C.C.P.F. performed the detector calibrations and established the metrological traceability of the measurements. Y.M. and L.C.C.P.F. conducted the experimental measurements. Y.M., L.C.C.P.F., and M.L. developed the data-analysis methodology, analysed the experimental results, and interpreted the findings.
Y.M. and M.L. prepared the original manuscript, with scientific contributions from all coauthors. A.A.E.H., C.J.C., and M.L. contributed to the conception of the broader research programme, funding acquisition, and scientific supervision. All authors reviewed and revised the manuscript and approved the final version.

\item \textbf{Use of generative AI:}
During the preparation of this manuscript, the authors used Google Gemini and OpenAI/ChatGPT to assist with initial manuscript writing, language refinement, and software code development. After using this tool, the authors reviewed, verified and edited the content as needed and assume full responsibility for the published work.
\end{itemize}

\noindent


\begin{appendices}

\section{Balanced heterodyne receiver calibration}\label{app:receiver_calibration}

Quantitative phase-space metrology requires a fully characterized detection chain linking digital voltage quadratures to SI-traceable optical field amplitudes and quantum vacuum units.

\subsection{SI-traceable optical-power reference}
\label{subsec:power_traceability}

SI traceability of the optical-power measurements is established through calibrated radiometric standards at Danish Fundamental Metrology (DFM), supported by a bilateral comparison with the National Physical Laboratory (NPL). An InGaAs trap detector developed at the National Institute of Standards and Technology (NIST) was employed as a working and transfer standard, providing a common radiometric reference for comparing optical-power measurements at DFM and NPL. The detector follows the design reported by Rogers et al.~\cite{bibRogersTrap2025} (with smaller-area photodiodes) and is designed to couple fibre-delivered and collimated free-space light with equal efficiency, ensuring identical responsivity for both delivery methods. The use of InGaAs trap detectors as high-accuracy radiometric transfer standards has also been demonstrated by Rahmouni et al.~\cite{bibRahmouniTrap2025}.

At \qty{1542}{\nano\meter}, the NPL free-space calibration yielded a responsivity of \qty{1.1588}{\ampere\per\watt}, with a relative expanded uncertainty of $0.414\,\%$ ($k = 2.02$; standard uncertainty $u_{\mathrm{ref}} = 0.205\,\%$ at $k = 1$). Corresponding measurements at DFM yielded responsivities of \qty{1.1548}{\ampere\per\watt} $\pm$ \qty{0.0048}{\ampere\per\watt} and \qty{1.1565}{\ampere\per\watt} $\pm$ \qty{0.0087}{\ampere\per\watt}, using calibrated thermopile and integrating-sphere references, respectively. These correspond to relative deviations of $-0.345\,\%$ and $-0.198\,\%$ from the NPL reference, providing a quantitative bilateral comparison of the two established radiometric scales.

To calibrate the Thorlabs S122C germanium power meter against the trap detector at \qty{1542}{\nano\meter}, the fibre-delivered beam from the stabilized source was measured alternately with the trap detector and the S122C (connected through the same FC/PC adapter used in the experiment so that connector and coupling effects are included) at a reference power of \qty{100.65}{\micro\watt}. At this calibration point, the S122C registered \qty{99.36}{\micro\watt}, corresponding to a relative offset of $-1.28\,\%$ (calibration factor $1.0130$) with an expanded calibration uncertainty of \qty{0.75}{\micro\watt} ($0.75\,\%$ relative at $k = 2$, or $u_{\mathrm{comp}} = 0.37\,\%$ at $k = 1$) evaluated through DFM's radiometric traceability chain (with the NPL calibration serving as a bilateral check). Across other operating power levels, an additional expanded linearity uncertainty of $0.50\,\%$ ($k = 2$, or $u_{\mathrm{lin}} = 0.25\,\%$ at $k = 1$) is included. Combining the calibration standard uncertainty ($0.37\,\%$) and the linearity standard uncertainty ($0.25\,\%$) in quadrature yields a power-meter calibration standard uncertainty of $u_{\mathrm{cal}} = 0.45\,\%$ ($k = 1$; expanded uncertainty $U_{\mathrm{cal}} = 0.90\,\%$ at $k = 2$).

The trap detector serves as a transfer reference for DFM's optical-power measurement chain, including the calibration and validation of laboratory optical power meters. In the present all-fibre-coupled testbed, the upstream optical power $P_{\mathrm{up}}$ is monitored through the first 98:2 fibre coupler (C), followed by a second 98:2 attenuation stage (B) leading to the transmitter--receiver fibre interface $P_{\mathrm{in}}$, as illustrated in Fig.~\ref{fig:schematic_diagram}. Because the source and detection subsystems are characterized together in an integrated fibre chain, the optical power $P_{\mathrm{d}}$ emerging from a single output port of the balanced 50:50 coupler (A) is related directly to the upstream reference by
\begin{equation}
    P_{\mathrm{d}} = \gamma P_{\mathrm{up}},
    \label{eq:p_opt_coupling}
\end{equation}
where $\gamma$ is the experimentally determined single-arm optical transfer factor accounting for the cascaded splitting ratios, fibre connectors, coupler insertion losses, and coupling losses. For a symmetric 50:50 coupler, the total signal power incident across both photodiodes of the balanced receiver is $P_{\mathrm{sig,det}} = 2 P_{\mathrm{d}} = 2\gamma P_{\mathrm{up}}$. In scenarios requiring a strict physical separation between the state-generation and state-detection modules (such as independent transmitter certification or field deployment), the fibre connector $P_{\mathrm{in}}$ serves as the input reference plane for the receiver. Decoupling the transmitter output calibration from the receiver's 50:50 coupler loss then requires an additional characterization of the transfer ratio $P_{\mathrm{in}}/P_{\mathrm{int}}$ between the intermediate 98\% tap port ($P_{\mathrm{int}}$) of coupler~B and the output reference plane ($P_{\mathrm{in}}$), combined with the first-stage ratio $P_{\mathrm{int}}/P_{\mathrm{up}}$, while the receiver insertion loss is evaluated separately via $P_{\mathrm{d}}/P_{\mathrm{in}}$.

\subsection{Detection efficiency and shot-noise calibration}\label{subsec:detection_efficiency}

For the radiometric photon-number cross-validation (Section~\ref{subsec:photon_number}), we use a calibrated, SI-traceable DC photodiode reference decoupled from the heterodyne receiver characterization. Bare InGaAs photodiodes from the same batch were calibrated at $\lambda = \qty{1542}{\nano\meter}$ against the DFM radiometric chain (traceable to the NIST trap detector), yielding an ensemble-mean quantum efficiency of $\bar{\eta}_{\mathrm{PD}} = (86.7 \pm 1.3)\,\%$ (expanded uncertainty, $k = 2$), where the combined uncertainty incorporates both the DC calibration uncertainty and the ensemble standard deviation covering inter-diode variation.

To test whether DC bare-photodiode calibration remains valid under balanced heterodyne operation at megahertz intermediate frequencies and to rule out power-dependent nonlinearity or RF roll-off, we also measure the in-situ heterodyne detection efficiency $\eta_{\mathrm{het}}(f)$ at candidate beat frequencies.
 For each recorded time trace $V(t)$, the single-sided electrical power spectral density $S_P(f)$ across the RF load impedance $R = \qty{50}{\ohm}$ is computed via the fast Fourier transform (FFT) under a rectangular window to conserve Parseval energy. Integrated electrical powers for the heterodyne signal ($P_{\mathrm{elec},\,\mathrm{sig}}$), the shutter-closed LO-on baseline ($P_{\mathrm{elec},\,\mathrm{base}}$), and the LO-off electronic dark noise ($P_{\mathrm{elec},\,\mathrm{el}}$) are extracted over an integration bandwidth $B_{\mathrm{int}} = \qty{1}{\mega\hertz}$ centered at the target beat frequency $f$:
\begin{equation}
    P_{\mathrm{elec}}(f) = \int_{f - B_{\mathrm{int}}/2}^{f + B_{\mathrm{int}}/2} S_P(f')\,\mathrm{d}f'.
    \label{eq:integrated_power}
\end{equation}

The net electrical beat power is obtained by subtracting the ensemble-averaged shutter-closed baseline (shot noise plus electronic dark noise), $P_{\mathrm{elec},\,\mathrm{net}} = P_{\mathrm{elec},\,\mathrm{sig}} - \langle P_{\mathrm{elec},\,\mathrm{base}} \rangle$, whereas the pure LO shot-noise floor is isolated as $\langle P_{\mathrm{elec},\,\mathrm{SN}} \rangle = \langle P_{\mathrm{elec},\,\mathrm{base}} \rangle - P_{\mathrm{elec},\,\mathrm{el}}$. For balanced heterodyne detection of a monochromatic signal of total incident power $P_{\mathrm{sig,det}}$ across both photodiodes, the integrated electrical signal-to-shot-noise power ratio over RF bandwidth $B_{\mathrm{int}}$ obeys $P_{\mathrm{elec},\,\mathrm{net}} / \langle P_{\mathrm{elec},\,\mathrm{SN}} \rangle = \eta_{\mathrm{het}}(f)\,P_{\mathrm{sig,det}} / (\hbar\omega_0 B_{\mathrm{int}})$. Because the transfer calibration $P_{\mathrm{opt}} = P_{\mathrm{d}} = \gamma P_{\mathrm{up}}$ is referenced to a single output port of the symmetric 50:50 coupler, the total signal power across both photodiodes is $P_{\mathrm{sig,det}} = 2 P_{\mathrm{opt}}$, yielding the in-situ heterodyne efficiency
\begin{equation}
    \eta_{\mathrm{het}}(f) = \frac{\hbar \omega_0}{2\, P_{\mathrm{opt}}}\, B_{\mathrm{int}} \left( \frac{P_{\mathrm{elec},\,\mathrm{net}}}{ \langle P_{\mathrm{elec},\,\mathrm{SN}} \rangle } \right),
    \label{eq:quantum_efficiency_script}
\end{equation}
where $\hbar \omega_0 = h c / \lambda_0$ is the photon energy at $\lambda_0 \approx \qty{1542.38}{\nano\meter}$.

\begin{figure}[htbp]
    \centering
    \includegraphics[width=\linewidth]{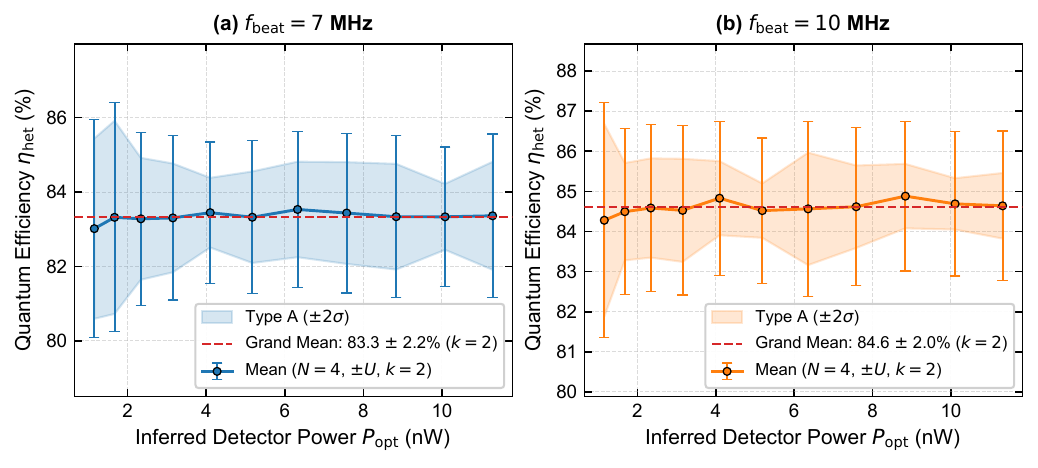}
    \caption{\textbf{In-situ heterodyne verification of receiver quantum efficiency ($\eta_{\mathrm{het}}$) versus optical power.} \textbf{(a)}~$f_{\mathrm{beat}} = \qty{7}{\mega\hertz}$ and \textbf{(b)}~$f_{\mathrm{beat}} = \qty{10}{\mega\hertz}$ across inferred detector powers from $\qty{1}{\nano\watt}$ to $\qty{11}{\nano\watt}$. Solid markers with vertical error bars represent the ensemble mean over repeated scans ($N = 4$) and the combined GUM expanded uncertainties ($\pm U$, $k = 2$), shaded regions denote $\pm 2\sigma$ Type~A repeatability intervals, and dashed red lines indicate the grand-mean efficiencies ($(83.3 \pm 2.2)\,\unit{\percent}$ and $(84.6 \pm 2.0)\,\unit{\percent}$, $k = 2$), in agreement with the independent DC photodiode calibration $\bar{\eta}_{\mathrm{PD}} = (86.7 \pm 1.3)\,\unit{\percent}$.}
    \label{fig:Heterodyne_Beat_Frequency_Comparison}
\end{figure}

Figure~\ref{fig:Heterodyne_Beat_Frequency_Comparison} shows $\eta_{\mathrm{het}}(f)$ extracted via Eq.~(\ref{eq:quantum_efficiency_script}) at $f_{\mathrm{beat}} = \qty{7}{\mega\hertz}$ and $f_{\mathrm{beat}} = \qty{10}{\mega\hertz}$ across inferred detector optical powers from $\qty{1}{\nano\watt}$ to $\qty{11}{\nano\watt}$. Across $N = 4$ repeated scans, the flat power response confirms negligible saturation or power-dependent nonlinearity at operational powers, yielding grand-mean effective efficiencies of $(83.3 \pm 2.2)\,\unit{\percent}$ at \qty{7}{\mega\hertz} and $(84.6 \pm 2.0)\,\unit{\percent}$ at \qty{10}{\mega\hertz} (combined GUM expanded uncertainties, $k = 2$, incorporating Type~A scan dispersion, the optical transfer factor $u_\gamma$, and upstream power-meter calibration $u_{\mathrm{cal}}$). Both values lie just below the independent DC photodiode calibration $\bar{\eta}_{\mathrm{PD}} = (86.7 \pm 1.3)\,\unit{\percent}$ (by $2.1$ percentage points at \qty{10}{\mega\hertz} and $3.4$ percentage points at \qty{7}{\mega\hertz}, with individual expanded uncertainty intervals overlapping), corresponding to a relative ratio $\eta_{\mathrm{het}}/\bar{\eta}_{\mathrm{PD}} \approx 96\,\%\text{--}98\,\%$ across the free-space receiver interface and confirming a uniform response across the operational intermediate-frequency band. Digital filtering of the demodulated quadrature signal incorporates a fourth-order zero-phase Butterworth bandpass filter ($f_{\mathrm{HP}} = \qty{20.0}{\kilo\hertz}$, $f_{\mathrm{LP}} = \qty{1.0}{\mega\hertz}$) with an equivalent noise bandwidth of $B_{\mathrm{ENBW}} = \qty{0.8756}{\mega\hertz}$. All experimental calibration constants are summarized in Table~\ref{tab:calibration_parameters}.

\begin{table}[htbp]
    \centering
    \caption{Summary of experimental calibration values and detection parameters (all uncertainties denote expanded uncertainties at coverage factor $k = 2$).}
    \label{tab:calibration_parameters}
    \vspace{2mm}
    \begin{tabular}{llcc}
        \toprule
        \textbf{Parameter} & \textbf{Symbol} & \textbf{Value} & \textbf{Unit} \\
        \midrule
        Optical Transfer Factor & $\gamma$ & $(1.325 \pm 0.023)\times 10^{-4}$ & -- \\
        Independent Photodiode Quantum Efficiency (DC, \qty{1542}{\nano\meter}) & $\bar{\eta}_{\mathrm{PD}}$ & $86.7 \pm 1.3$ & \unit{\percent} \\
        In-Situ Heterodyne Efficiency (\qty{7}{\mega\hertz} / \qty{10}{\mega\hertz}) & $\eta_{\mathrm{het}}$ & $83.3 \pm 2.2$ / $84.6 \pm 2.0$ & \unit{\percent} \\
        Shot-Noise Clearance (\qty{7}{\mega\hertz} / \qty{10}{\mega\hertz}) & $C$ & $14.5$ / $14.2$ & \unit{\deci\bel} \\
        High-Pass Cutoff Frequency & $f_{\mathrm{HP}}$ & $20.0$ & \unit{\kilo\hertz} \\
        Low-Pass Cutoff Frequency & $f_{\mathrm{LP}}$ & $1.0$ & \unit{\mega\hertz} \\
        Effective Noise Bandwidth & $B_{\mathrm{ENBW}}$ & $0.8756$ & \unit{\mega\hertz} \\
        \bottomrule
    \end{tabular}
\end{table}

\subsection{Receiver uncertainty budget}\label{subsec:receiver_uncertainty}

The metrological uncertainty budget of the balanced heterodyne receiver and radiometric cross-validation model [Eq.~(\ref{eq:n_radiometric})] is evaluated in accordance with the Guide to the Expression of Uncertainty in Measurement (GUM), separating Type~A (statistical) and Type~B (systematic) contributions. Because the signal and shutter-closed baseline are acquired under identical electronic gain settings, static preamplifier gain cancels in the normalization ratio, while oscilloscope ADC quantization and laser wavelength uncertainty are negligible over the operating dynamic range. The primary uncertainty components accounted for are:
\begin{enumerate}
    \item Optical power meter calibration uncertainty ($u_{\mathrm{cal}}$, Type~B), traceable to DFM's radiometric standards;
    \item Optical attenuation and transfer factor uncertainty ($u_\gamma$, Type~A/B) across fiber interconnects, variable attenuators, and splitters, combining repeated transfer dispersion (Type~A: $0.85\,\%$ at $k = 1$, or $1.70\,\%$ at $k = 2$) with instrument linearity uncertainty (Type~B: $0.25\,\%$ at $k = 1$, or $0.50\,\%$ at $k = 2$);
    \item Photodiode quantum efficiency uncertainty ($u_{\eta,\mathrm{PD}}$, Type~A/B), derived from the calibrated DC photodiode reference $\bar{\eta}_{\mathrm{PD}}$;
    \item Point-to-point statistical uncertainty of the RF sideband-to-pilot power partition ratio ($u_{R,\mathrm{elec}}$, Type~A), evaluated as the median standard error of the mean across the four QPSK phases for each realization.
\end{enumerate}

Because $u_{\mathrm{cal}}$, $u_\gamma$, and $u_{\eta,\mathrm{PD}}$ originate from separate pre-experiment calibrations and are applied as fixed constants across all realizations of the 2D QPSK sweep, they act collectively as a correlated systematic scale uncertainty that does not average down with additional sweep realizations (even though $u_\gamma$ and $u_{\eta,\mathrm{PD}}$ incorporate Type~A repeatability sub-components from their respective calibration measurements). Summing these three shared calibration contributions in quadrature defines the systematic-only relative standard uncertainty ($k = 1$),
\begin{equation}
    u_{\mathrm{sys}} = \sqrt{
        u_{\mathrm{cal}}^2
        + u_\gamma^2
        + u_{\eta,\mathrm{PD}}^2
    },
    \label{eq:sys_uncertainty}
\end{equation}
which establishes the $\pm U_{\mathrm{sys}} = \pm 2 u_{\mathrm{sys}}$ ($\pm 2.50\,\%$, or $\pm\qty{0.11}{\deci\bel}$) reference band in Fig.~\ref{fig:photon_number_calibration}(b) and sets the lower bound on the uncertainty of the mean calibration discrepancy. Adding the point-to-point statistical uncertainty of the RF sideband-to-pilot power ratio ($u_{R,\mathrm{elec}}$, evaluated as the standard error of the mean across the four QPSK phases for each realization, together with the negligible four-phase repeatability of $P_{\mathrm{up}}$) yields the combined relative standard uncertainty ($k = 1$) of $\langle n_{\mathrm{rad}} \rangle$,
\begin{equation}
    u_{\mathrm{c}} = \sqrt{
        u_{\mathrm{sys}}^2
        + u_{R,\mathrm{elec}}^2
    }
    = \sqrt{
        u_{\mathrm{cal}}^2
        + u_\gamma^2
        + u_{\eta,\mathrm{PD}}^2
        + u_{R,\mathrm{elec}}^2
    },
    \label{eq:combined_uncertainty}
\end{equation}
scaled to the expanded relative uncertainty $U = k\,u_{\mathrm{c}}$ at coverage factor $k = 2$ (approximately \qty{95}{\percent} confidence level). The complete receiver and cross-validation uncertainty budget is summarized in Table~\ref{tab:receiver_uncertainty}.

\begin{table}[htbp]
    \centering
    \small
    \setlength{\tabcolsep}{6pt}
    \caption{GUM uncertainty budget for the radiometrically referenced mean photon number $\langle n_{\mathrm{rad}} \rangle$ across the operational intermediate-frequency band ($f_{\mathrm{s}} = \qty{7}{\mega\hertz}$, $f_{\mathrm{p}} = \qty{10}{\mega\hertz}$). Individual input components are combined in quadrature as relative standard uncertainties ($k = 1$) and reported as expanded uncertainties at coverage factor $k = 2$ (approximately \qty{95}{\percent} confidence level).}
    \label{tab:receiver_uncertainty}
    \vspace{2mm}
    \begin{tabular}{@{}p{7.0cm}lcc@{}}
        \toprule
        \textbf{Source of uncertainty} & \textbf{Symbol} & \textbf{Type} & \textbf{Exp.\ ($k=2$, \%)} \\
        \midrule
        Power meter response calibration & $U_{\mathrm{cal}}$ & B & $0.90$ \\
        \addlinespace[4pt]
        Optical transfer factor ($\gamma = P_{\mathrm{d}}/P_{\mathrm{up}}$) & $U_\gamma$ & A/B & $1.77$ \\
        \addlinespace[4pt]
        Calibrated photodiode quantum efficiency ($\bar{\eta}_{\mathrm{PD}}$) & $U_{\eta,\mathrm{PD}}$ & A/B & $1.52$ \\
        \addlinespace[4pt]
        Sideband electrical power ratio (four-phase SEM, median) & $U_{R,\mathrm{elec}}$ & A & $2.16$ \\
        \midrule
        \textbf{Systematic-only scale uncertainty} ($U_{\mathrm{cal}}, U_\gamma, U_{\eta,\mathrm{PD}}$; $\pm\qty{0.11}{\deci\bel}$) & $U_{\mathrm{sys}}$ & -- & $2.50$ \\
        \addlinespace[4pt]
        \textbf{Combined expanded median uncertainty} ($\langle n_{\mathrm{rad}} \rangle$) & $U$ & -- & $3.33$ \\
        \addlinespace[4pt]
        \textbf{Coherent-state displacement} ($|\alpha| = \sqrt{\langle n_{\mathrm{rad}} \rangle}$) & $U$ & -- & $1.67$ \\
        \bottomrule
    \end{tabular}
\end{table}

Propagating these uncertainties through the measurement model yields median expanded relative uncertainties ($k = 2$) of $U = 3.33\,\%$ for the radiometrically referenced mean photon number $\langle n_{\mathrm{rad}} \rangle$ and $U = 1.67\,\%$ for the coherent-state displacement $|\alpha| = \sqrt{\langle n_{\mathrm{rad}} \rangle}$. Across the 145-minute sweep, the reconstructed optical phase exhibits a global standard deviation of $\sigma_Q = 1.07^\circ$ ($\qty{18.7}{\milli\radian}$; $k = 2$ $\chi^2$ interval: $0.98^\circ$ to $1.18^\circ$), while the normalized quadrature variances $V_X$ and $V_P$ remain consistent with unity within their Type~A realization uncertainties (Fig.~\ref{fig:cv_qkd_metrics}(d)).

\end{appendices}




\bibliography{sn-bibliography}

\end{document}